\documentclass[twocolumn]{aastex631}

\usepackage[a4paper,margin=2.5cm]{geometry}
\usepackage{graphicx}   
\usepackage{amsmath,amssymb} 
\usepackage{hyperref}   
\usepackage{physics}    
\usepackage{float}
\usepackage{enumitem}
\usepackage{placeins}
\usepackage{xcolor}

\shorttitle{Gaia Snail}
\shortauthors{ }

\begin{document}

\title{Tracing the Origin of the Gaia Snail with Stellar Populations of Different Ages}

\correspondingauthor{Yang Huang}
\email{huangyang@ucas.ac.cn}

\author[0009-0004-6228-3816]{Guiting Tian}
\affiliation{School of Astronomy and Space Science, University of Chinese Academy of Sciences, Beijing 100049, China}

\author[0000-0003-3250-2876]{Yang Huang}
\affiliation{School of Astronomy and Space Science, University of Chinese Academy of Sciences, Beijing 100049, China}

\author{Qikang Feng}
\affiliation{Department of Astronomy, School of Physics, Peking University,
Beijing 100871, China}
\affiliation{Kavli Institute for Astronomy and Astrophysics, Peking University, Beijing 100871, China}

\author{Junxian Lin}
\affiliation{Department of Astronomy, School of Physics and Astronomy, Shanghai Jiao Tong University, 800 Dongchuan Road, Shanghai 200240, China}
\affiliation{State Key Laboratory of Dark Matter Physics, School of Physics and Astronomy, Shanghai Jiao Tong University, 800 Dongchuan Road, Shanghai 200240, China}

\author{Chun Wang}
\affiliation{Tianjin Astrophysics Center, Tianjin Normal University, Tianjin 300387, China}

\author{Weijia Sun}
\affiliation{Leibniz-Institut für Astrophysik Potsdam (AIP), An der Sternwarte 16, 14482 Potsdam, Germany}

\author{Zhaoyu Li}
\affiliation{Department of Astronomy, School of Physics and Astronomy, Shanghai Jiao Tong University, 800 Dongchuan Road, Shanghai 200240, China}
\affiliation{State Key Laboratory of Dark Matter Physics, School of Physics and Astronomy, Shanghai Jiao Tong University, 800 Dongchuan Road, Shanghai 200240, China}

\author{Ding-fang Zeng}
\affiliation{Institute of Theoretical Physics, Beijing University of Technology, Beijing 100124, China}

\begin{abstract}
The Gaia snail is a notable phase-space signature in the Milky Way that is interpreted as the imprint of recent perturbation events, although its origin remains hotly debated. To investigate the formation mechanism of the Gaia snail, we construct a large stellar sample of 4.4 million LAMOST–Gaia stars with full 6D phase-space information and precise age estimates. We divide the sample into stellar age ($\tau$) bins to characterize the age dependence of the Gaia snail features and trace their origin. 
We find that the snail is not clearly visible in the youngest bin with $\tau < 1.3\ \mathrm{Gyr}$, becomes prominent in relatively young population with $1.3 < \tau < 3.0\ \mathrm{Gyr}$, and is less distinct but remains detectable up to $8.0 < \tau < 13.0\ \mathrm{Gyr}$. 
These findings are further confirmed by a quantitative Fourier analysis of the phase-space distribution.
Mock data are further generated to assess the impact of observational noise and limited sample size on the youngest stars ($\tau < 1.3\ \mathrm{Gyr}$). The snail feature is found to remain detectable under these conditions, implying that the weak snail signal in the youngest age bin is unlikely to be solely caused by observational limitations.
This age dependence suggests that the perturbation may have occurred less than 1.3 Gyr ago. 
Our results provide a new age-based constraint on the timing of the perturbation responsible for the Gaia snail.
\end{abstract}


\section{Introduction}
The Milky Way (MW) is a non-equilibrium system undergoing a variety of perturbations. As the dominant stellar component, the Galactic disk exhibits a range of dynamical responses, including large-scale features such as the warp (e.g., \citealt{chen_intuitive_2019,huang2024}), rings and radial waves \citep{xu_rings_2015}, as well as phase-space substructures like ridges \citep{antoja_dynamically_2018} and moving groups \citep{antoja_origin_2008}. 
With the advent of high-precision 6D kinematic data from Gaia DR3 \citep{collaboration_gaia_2016}, these signatures can now be mapped in phase space with unprecedented precision. Among them, one of the most striking discoveries is the so-called Gaia snail, a tightly wound spiral pattern in the $Z$--$V_Z$ phase space first reported by \citet{antoja_dynamically_2018}. This feature encodes a strong correlation between the vertical position and velocity of stars in the solar neighborhood and provides direct evidence of incomplete phase mixing in the Galactic disk.

The Gaia snail is widely interpreted as the imprint of vertical phase mixing induced by a perturbation to the Galactic disk, where stars undergo anharmonic oscillations about the disk mid-plane \citep{antoja_dynamically_2018,bland-hawthorn_galah_2019,tremaine_geometry_1999}. However, the origin of the perturbation that initiated this process remains under hot debate. By assuming a Galactic potential and modeling the winding of the phase-space spiral, \citet{antoja_dynamically_2018} estimated that the perturbation responsible for the Gaia snail likely occurred approximately 300--900 Myr ago. One leading class of explanations invokes external perturbers, among which the Sagittarius dwarf galaxy is considered one of the most promising candidates. A key argument supporting the Sgr scenario is that its most recent pericentric passage, estimated to have occurred about 1 Gyr ago \citep{2020NatAs...4..965R}, broadly matches the timescale inferred from the observed phase-space spiral \citep{antoja_dynamically_2018}. Other external perturbers, such as dark matter subhalos, have also been explored \citep{tremaine_origin_2023}, although current studies suggest that dark subhalos alone are generally too weak to produce the Gaia snail on their own \citep{gilman_dark_2025}.
Alternatively, internal dynamical processes within the MW may also generate similar phase-space spirals. For example, the Galactic bar and spiral arms can excite bending and breathing modes in the disk \citep{grand_ever-present_2023, alinder_limitations_2024}, while bar buckling may induce large-scale vertical oscillations and generate prominent snail-like structures in phase space \citep{khoperskov_echo_2019}. Despite substantial theoretical progress and rapidly increasing observational efforts \citep{bennett_exploring_2022,hunt_multiple_2022,tremaine_origin_2023,banik_comprehensive_2023}, current observations still provide limited power to distinguish between the proposed scenarios. 

A key challenge is therefore to identify observational diagnostics that can effectively distinguish between these different scenarios and place constraints on the origin of the Gaia snail. One promising approach is to investigate the age dependence of the phase-space spiral. In principle, if the Gaia snail was triggered by a transient impulsive event, such as the passage of the Sagittarius dwarf galaxy through the MW disk, stars born after the perturbation would not participate in the subsequent phase mixing and therefore should not exhibit a clear snail signal. 
In contrast, if the spiral is continuously driven by long-lived perturbations, such as the Galactic bar or the spiral arms, 
the phase-space spiral may persist across stellar populations of different ages, including very young stars, although potentially with different morphologies. 
The age dependence of the snail therefore provides a natural diagnostic to discriminate between these scenarios.
\citet{tian_time_2018} carried out one of the first age-dependent studies of the Gaia snail and found that the spiral is most clearly visible for stars with ages $\tau < 6\ \mathrm{Gyr}$. However, their dataset suffered from limitations at both the young and old ends of the age distribution, leaving insufficient numbers of stars to draw firm conclusions in these age regimes, particularly at young ages, which are crucial for distinguishing between different origin scenarios. 
\citet{bland-hawthorn_galah_2019} later performed an age-dependent analysis using GALAH and Gaia DR2 data. They found that the inner `hook' of the phase spiral is stronger and clearer for dwarf stars younger than $\sim 3$ Gyr, while the center of the spiral becomes less distinct for older populations. 
In a complementary approach, \citet{li_dissecting_2020} showed that a prominent snail shell is primarily visible in colder orbits rather than hotter ones. To explain the absence of a significant spiral shell signal in hotter orbits, they suggested that the Galactic disk was perturbed at least 500 Myr ago. However, the detectability of the phase spiral also depends strongly on sample size and phase-space resolution. In particular, despite their larger velocity dispersions, old stellar populations should still exhibit a detectable snail structure provided that sufficiently large stellar samples are available, whereas very young populations may require much higher phase-space resolution because their snail signal are more difficult to identify due to their smaller anharmonic oscillation amplitudes

In this Letter, we construct a stellar sample of 4.4 million stars with full 6D phase-space information and precise age estimates to investigate the age dependence of the Gaia snail with unprecedented age resolution. Our sample spans stellar populations from younger than 1 Gyr, comparable to the proposed perturbation timescale associated with the Sagittarius dwarf galaxy, to populations as old as $\sim$13 Gyr, approaching the age of the Galactic disk itself. This enables us, for the first time, to systematically trace how the morphology of the phase spiral changes across nearly the full age range of the Milky Way disk. By using stellar ages as a rough clock for the perturbation, we place new constraints on its timing and provide clues to its possible origin.
The paper is organized as follows. Section~\ref{sec:data} describes the data selection, with particular focus on the age determination. Section~\ref{sec:resanddis} presents the main results, including both the observational analysis and mock-data tests, followed by a discussion. Conclusions are given in Section ~\ref{sec:con}.

\section{Data Selection}
\label{sec:data}
In this section, we describe the two main datasets and the reduction procedures used in this work. The first is a turn-off main-sequence/subgiant star sample constructed by Feng et al. (in prep.). This catalog is based on metallicities and extinctions estimated from $\sim 2 \times 10^8$ \textit{Gaia} XP spectra using SpecCLIP (\citealt{zhao_specclip_2026}, Zhang et al., in prep.), and accurate stellar ages are further derived through isochrone fitting, with typical relative age uncertainties better than 25\% (Feng et al., in prep.). The second is an early-type star sample from the LAMOST surveys presented by \citet{sun_exploring_2024}. Together, these datasets provide a large sample with age information and high-quality 6D phase-space measurements suitable for studying the age dependence of the Gaia phase spiral.

For all stars considered in this Letter, positions and proper motions are taken from \textit{Gaia} DR3 \citep{gaia2023}, distances are adopted from the \textit{Gaia} EDR3 geometric distance catalog of \citet{bailer-jones_estimating_2021}, and radial velocities are taken from the Gaia RVS \citep{gaia2023,katz_gaia_2023}. We compute the full 6D phase-space coordinates using the following Galactic parameters: the distance from the Sun to the Galactic center $R_\odot = 8.275\ \mathrm{kpc}$ \citep{collaboration_improved_2021}, the vertical distance of the Sun from the Galactic plane $Z_\odot = 25\ \mathrm{pc}$ \citep{juric_milky_2008}, the solar peculiar velocity with respect to the LSR $(U,V,W)_\odot = (7.01, 10.13, 4.95)\ \mathrm{km\ s^{-1}}$ \citep{huang_determination_2015}, and a flat rotation curve with a circular velocity of $V_c(R_0) = 234.04\ \mathrm{km\ s^{-1}}$ \citep{zhou_circular_2023}.

To propagate observational uncertainties into the derived phase-space quantities, we perform Monte Carlo error simulations. For each star, we generate 500 realizations of its observables by sampling the distance, proper motions, and radial velocity assuming Gaussian uncertainties. The distance uncertainty is taken as half of the quoted upper and lower bounds from \citet{bailer-jones_estimating_2021}. For each realization, we recompute the full phase-space coordinates i.e. 3D positions and 3D velocities. Their uncertainties are then estimated as half the difference between the 84th and 16th percentiles of the resulted distributions from Monte Carlo simulations. The typical uncertainties of the parameters $Z$, $V_Z$, $V_R$ and $V_\phi$ are $\sigma_{Z,\mathrm{typ}} = 0.005\ \mathrm{kpc}$, $\sigma_{V_Z,\mathrm{typ}} = 0.877\ \mathrm{km\ s^{-1}}$, $\sigma_{V_R,\mathrm{typ}} = 2.656\ \mathrm{km\ s^{-1}}$ and $\sigma_{V_\phi,\mathrm{typ}} = 0.564\ \mathrm{km\ s^{-1}}$, respectively.

Both the turn-off and early-type star samples were required to (1) have $\mathrm{[Fe/H]} > -1$, (2) lie within 6 kpc from the Sun, (3) have Galactocentric radii in the range $|R - R_0| < 1~\mathrm{kpc}$, and (4) satisfy $|V_{\rm los}| < 500\ \mathrm{km\ s^{-1}}$. For the turn-off sample, we further required relative age uncertainties smaller than $30\%$. For the early-type star sample, we further required (1) $\log g > 3.5$, (2) spectral signal-to-noise ratio $\mathrm{S/N} > 20$, and (3) $T_{\rm eff} > 7740\ \mathrm{K}$, corresponding to stellar ages younger than $\sim 1.3\ \mathrm{Gyr}$ \citep{wang_spatial_2023}.
These selections yield 4,609,918 stars in the turn-off sample and 32,617 stars in the early-type sample. For the construction of the $Z$--$V_Z$ phase-space maps and the subsequent Fourier analysis, the coordinates in each age bin are normalized by the corresponding dispersions, $\sigma_Z$ and $\sigma_{V_Z}$. We then restrict the analyzed region to $|Z/\sigma_Z| < 3$ and $|V_Z/\sigma_{V_Z}| < 3$. After applying this phase-space restriction, the effective numbers of stars used in the maps are 4,382,418 for the turn-off sample and 32,546 for the early-type sample.

\begin{figure}[t]
  \centering
  \includegraphics[width=0.48\textwidth]{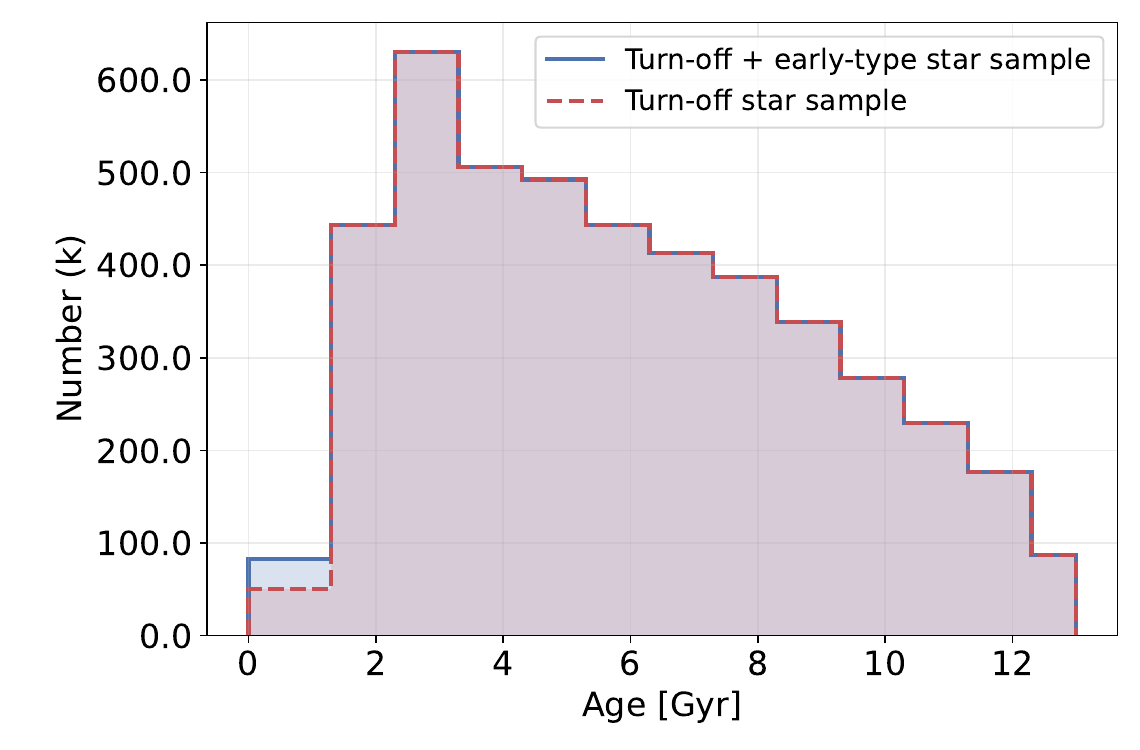}
  \caption{The age distribution of the stellar sample. The red dashed line indicates the age distribution of the turn-off star sample, while the blue solid line shows the combined sample.}
  \label{fig:age}
\end{figure}

Figure~\ref{fig:age} presents the age distribution of the combined sample. The broad age coverage enables us to investigate the age dependence of the Gaia snail from very young populations to stars approaching the age of the Galactic disk, with exceptionally high age resolution.

\section{Results and Discussion}
\label{sec:resanddis}
\subsection{The snail shell at different ages}
\label{subsec:snailage}
\begin{figure*}[t]
  \centering
  \includegraphics[width=0.85\textwidth]{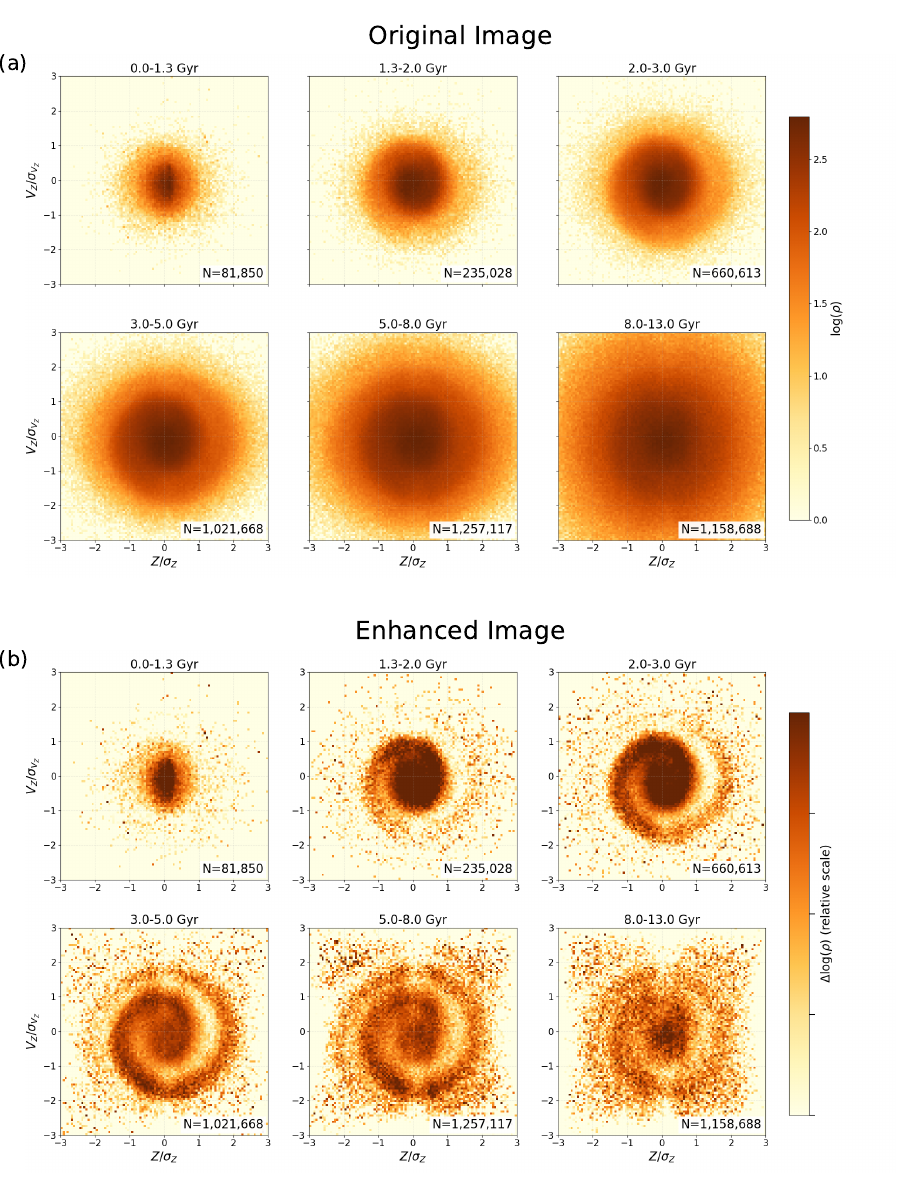}
  \caption{The phase-space distribution of stars in different age bins. In each panel, $Z$ and $V_Z$ are normalized by the dispersions, $\sigma_Z$ and $\sigma_{V_Z}$, respectively, calculated from the full stellar sample. Only stars within $|Z/\sigma_Z|<3$ and $|V_Z/\sigma_{V_Z}|<3$ are shown. The original and enhanced images are constructed on a $100 \times 100$ pixel grid in the normalized phase space (i.e. pixel scale $\sim 0.06$ per pixel in both axes). The number $N$ in each panel denotes the number of stars used to construct that panel. (a) Raw $Z-V_Z$ distribution among different age ranges, the color scale represents the logarithm of the number density. (b) The same distribution after subtracting a Gaussian-smoothed background. These enhanced images are shown with a independently adjusted color scales for each panel to better visualize the phase spiral features.}
  \label{fig:3_1}
\end{figure*}

We divide our LAMOST-Gaia stellar sample into six stellar age bins from $0\ \mathrm{Gyr}$ to $13.0 \ \mathrm{Gyr}$, to investigate the snail pattern at different stellar ages. The youngest age bin is set to $0 < \tau < 1.3\ \mathrm{Gyr}$, corresponding to the age range covered by the early-type sample selected based on effective temperature. We normalize the $Z$ and $V_Z$ coordinates by the standard deviations, $\sigma_Z$ and $\sigma_{V_Z}$, calculated from the full stellar sample. This brings all panels to a comparable scale, facilitating a clear view of the phase-space spiral structure. Figure~\ref{fig:3_1} shows the distribution of the stars in the $Z$--$V_Z$ phase space, where both $Z$ and $V_Z$ are normalized by the dispersions, and only stars within $|Z/\sigma_Z|<3$ and $|V_Z/\sigma_{V_Z}|<3$ are shown. The original map is color-coded by the logarithm of the number density, while the enhanced map show the residual structures after subtracting a Gaussian-smoothed background. Overall, the snail is weak and diffused in the youngest bin, gradually emerges and shows a more extended spiral morphology as stellar age increases, and remains visible but becomes less distinct in the oldest bin. As shown in Fig.~\ref{fig:3_1}(b), to enhance the phase spiral features for existence verification and subsequent Fourier analysis in phase space, we subtract a smoothed background from the original data, where the background is generated using a Gaussian filter with a kernel of $\sigma = 10$ pixels on a $100\times100$ pixel grid. This smoothing scale is chosen to represent the large scale background component of the density map. The enhanced map is then obtained by subtracting this Gaussian smoothed background, which highlights the snail structure. The Gaussian smoothing is implemented using the \texttt{gaussian\_filter} from the \texttt{scipy.ndimage} package \citep{2020SciPy-NMeth}.

From these maps, we find that this one-armed snail signal clearly appears in the second age bins ($1.3 < \tau < 2.0\ \mathrm{Gyr}$). Moreover, despite mild fading, which is likely owing to the dynamically hotter orbits of older stars \citep{li_dissecting_2020}, the snail structure remains visible in the oldest age bin ($8.0 < \tau < 13.0\ \mathrm{Gyr}$), which is not reported in \citet{tian_time_2018}. For older stellar populations, which are kinematically hotter and reach larger vertical amplitudes, the phase-space spiral is expected to become progressively phase-mixed and therefore less distinct. This is because the vertical oscillation frequency depends on the oscillation amplitude in a non-harmonic potential, leading to a faster divergence of orbital phases and hence more rapid phase mixing \citep{binney_origin_2018, li_dissecting_2020}.

\begin{figure*}[t]
  \centering
  \includegraphics[width=\textwidth]{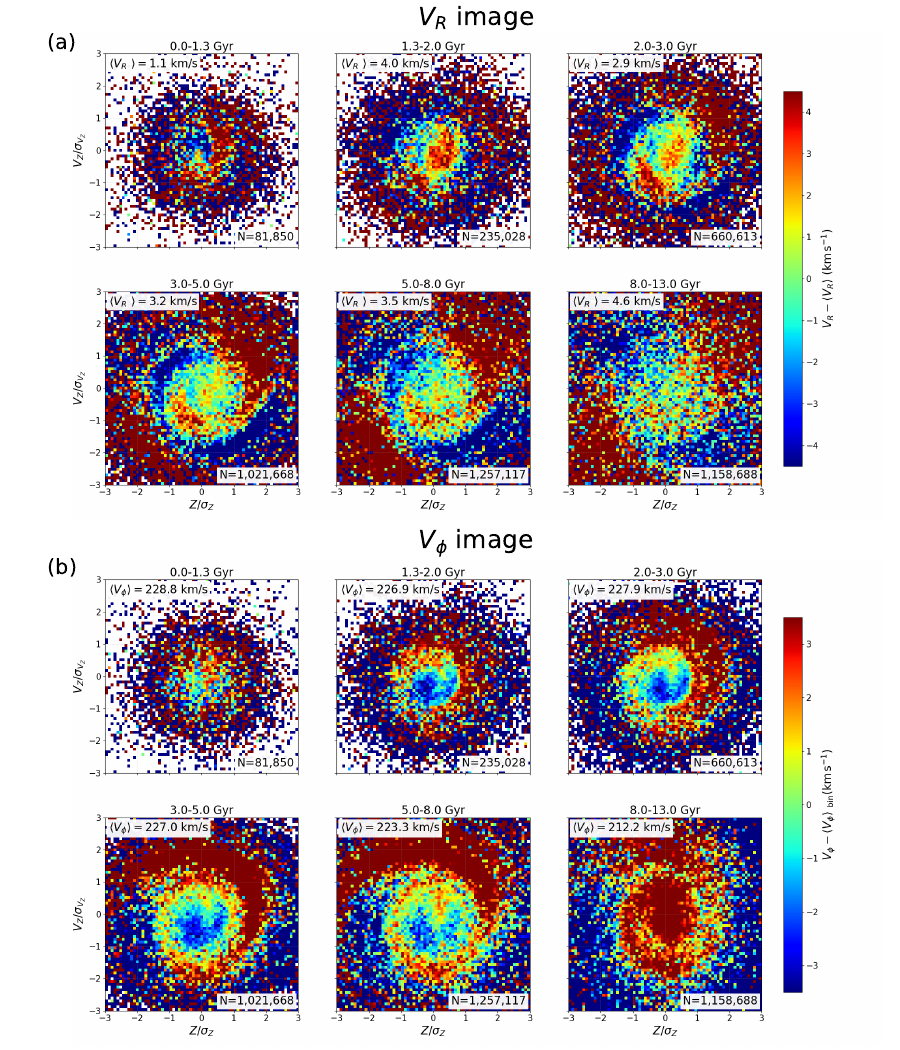}
  \caption{The phase-space distribution of stars in different age bins. In each panel, $Z$ and $V_Z$ are normalized by the corresponding dispersions, $\sigma_Z$ and $\sigma_{V_Z}$, respectively. Only stars within $|Z/\sigma_Z|<3$ and $|V_Z/\sigma_{V_Z}|<3$ are shown. Both $V_R$ and $V_\phi$ maps are constructed on a $100 \times 100$ pixel grid in the normalized phase space (i.e. pixel scale $\sim 0.06$ per pixel in both axes). The number $N$ in each panel denotes the number of stars used to construct that panel. To enchance the visibility of the snail pattern, the color-bar displays the velocity after subtracting the global average of each velocity component($V_R$ or $V_\phi$). (a) The $Z-V_Z$ plane color-coded by $V_R-\langle V_R \rangle$. (b) The same figure color-coded by $V_\phi-\langle V_\phi \rangle$.}
  \label{fig:3_2}
\end{figure*}

To completely investigate the morphology of the snail in $Z-V_Z$ space, we further examine the snail signal in the same phase space but color-coded by $V_R-\langle V_R \rangle$ and $V_\phi-\langle V_\phi \rangle$, as shown in Fig.~\ref{fig:3_2}. Both panels in Fig.~\ref{fig:3_2} display a trend similar with that seen in Fig.~\ref{fig:3_1}. In particular, the snail became more apparent in the intermediate-age bins. Meanwhile, the snail pattern become increasingly blurred in the oldest population. In this oldest bin, the snail feature is difficult to identify in the $V_R$ map, while in the $V_\phi$ map, the outer spiral structure becomes less distinct and the central region appears more filled.

To avoid relying solely on visual inspection, the next section employs a Fourier analysis to determine the presence and significance of the snail pattern across the stellar age bins.

\subsection{Fourier Analysis: quantitative identification of the Gaia snail}
\label{subsec:FA}
Previous studies have shown that Fourier analysis provides a useful way to quantify the strength of the one-armed phase spiral in the $Z-V_Z$ plane \citep{2022MNRAS.510..154G, 2025MNRAS.542.1987T, 2026A&A...710A.120W}.
Following these works, we adopt the implementation of Lin et al. (in prep.) to quantify the phase spiral in our sample by performing a Fourier analysis on a series of concentric rings segmented from the enhanced phase-space image. We then compute the intensity-weighted averages of the relative Fourier coefficients, denoted as $\langle \mathcal{A}_1 \rangle = \langle m_1/m_0 \rangle$, to characterize the overall strength of the phase spiral. Here, $m_0$ and $m_1$ denote the amplitudes of the zeroth- and first-order Fourier modes, respectively. Specifically, $m_0$ represents the axisymmetric component of the phase space image, while $m_1$ quantifies the asymmetry signal associated with the one-armed snail structure. The ratio $\langle m_1/m_0 \rangle$ therefore provides a measure of the relative strength of the snail signal.

\begin{figure}[htbp]
  \centering
  \includegraphics[width=0.48\textwidth]{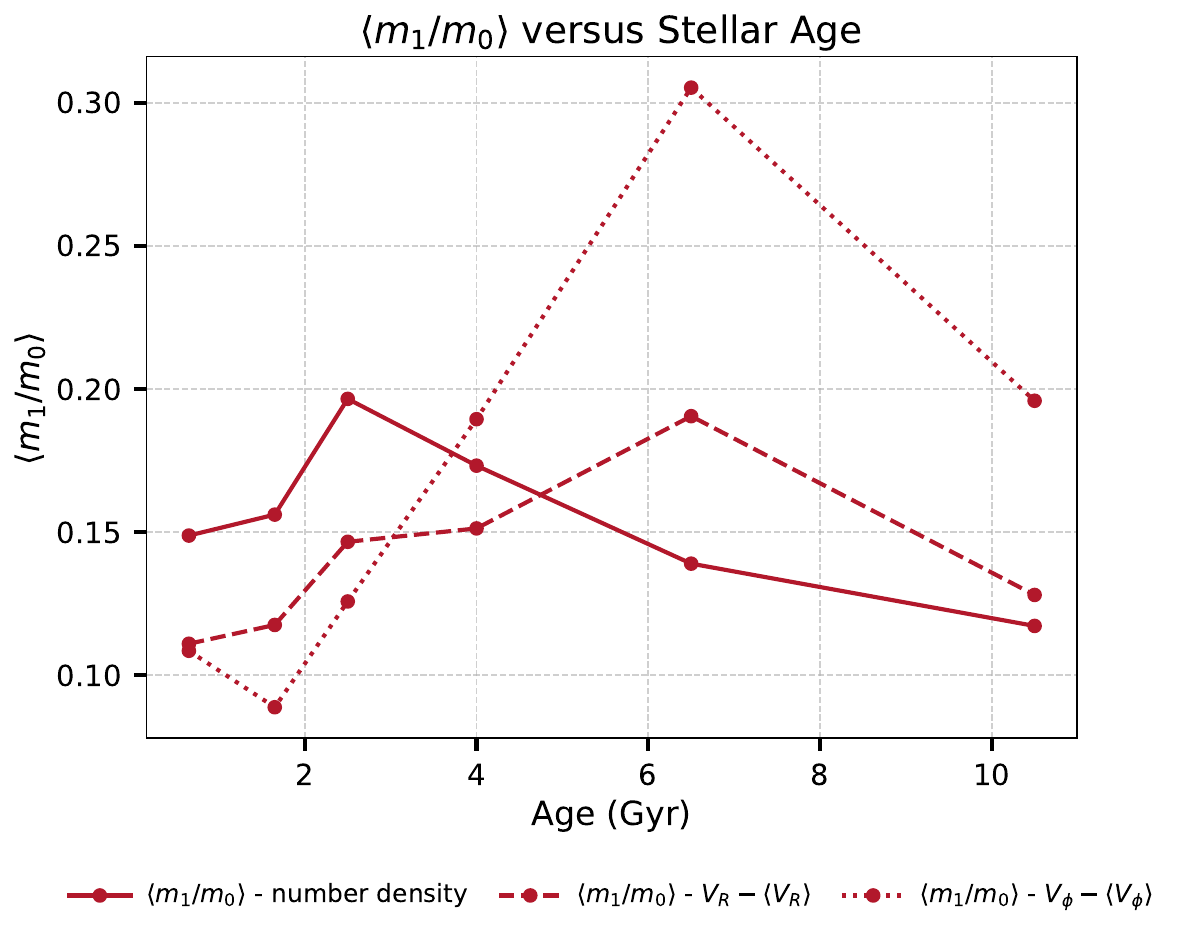
  }
  \caption{The relation of amplitude ratio and stellar age. The solid, dashed, and dotted lines mark the color bar of number density, $V_R-\langle V_R \rangle$, and $V_\phi-\langle V_\phi \rangle$, respectively.}
  \label{fig:fourierall}
\end{figure}

The overall strength of the phase spiral is characterized by the intensity-weighted average of the relative Fourier coefficients $\langle m_1/m_0 \rangle$. In this work, we focus on $\langle m_1/m_0 \rangle$ as a quantitative tracer of the one-armed asymmetry associated with the phase spiral. Fig.~\ref{fig:fourierall} shows $\langle m_1/m_0 \rangle$ as a function of stellar age across the six stellar age bins defined in the previous section. Each point represents one age bin and is located at its midpoint.

As shown in Fig.~\ref{fig:fourierall}, the $\langle m_1/m_0 \rangle$ ratio begins to rise in the second age bin ($1.3 < \tau < 2.0\ \mathrm{Gyr}$) for the number density, $V_R$ maps, while the rising point for $V_\phi$ maps is the third age bin ($2.0 < \tau < 3.0\ \mathrm{Gyr}$), indicating the emergence of the snail in all three cases.

Furthermore, for the number density map, $\langle m_1/m_0 \rangle$ reaches its peaks in the third age bin ($2.0 < \tau < 3.0\ \mathrm{Gyr}$), with a peak value of $\langle m_1/m_0 \rangle_{\rho} = 0.197$, where $\rho$ denotes the stellar number density. Comparing to the number density map, the $V_R$ and $V_\phi$ map showed a significant delay. For $V_R$ map, $\langle m_1/m_0 \rangle$ reaches the maximum point in the fifth age bin ($5.0 < \tau < 8.0\ \mathrm{Gyr}$), with the peak value of $\langle m_1/m_0 \rangle_{V_R} = 0.191$. For the $V_\phi$ map, $\langle m_1/m_0 \rangle$ also reaches its peaks in the fifth age bin ($5.0 < \tau < 8.0\ \mathrm{Gyr}$), with a peak value of $\langle m_1/m_0 \rangle_{V_\phi} = 0.305$. This relatively higher peak value $\langle m_1/m_0 \rangle_{V_\phi}$ in the $V_\phi$ map is also consistent with the more prominent snail morphology in the $V_\phi$ map than in the $V_R$ and number density maps. It is also worth noticed that for number density map, the signal strength decreases in the oldest age bin ($8.0 < \tau < 13.0\ \mathrm{Gyr}$), where $\langle m_1/m_0 \rangle_{\rho}$ becomes significantly lower than those in the younger age bins. The possible physical interpretation of this behavior is discussed in Section~\ref{subsec:disc}. 

Overall, the Fourier analysis reveals a consistent age dependence across the stellar number density, $V_R$, and $V_\phi$ maps. The snail signal is absent or very weak in the youngest age bin ($<1.3$ Gyr), becomes increasingly prominent at intermediate ages, and then gradually weakens toward older stellar populations while remaining detectable.

\begin{figure*}[t]
  \centering
  \includegraphics[width=\textwidth]{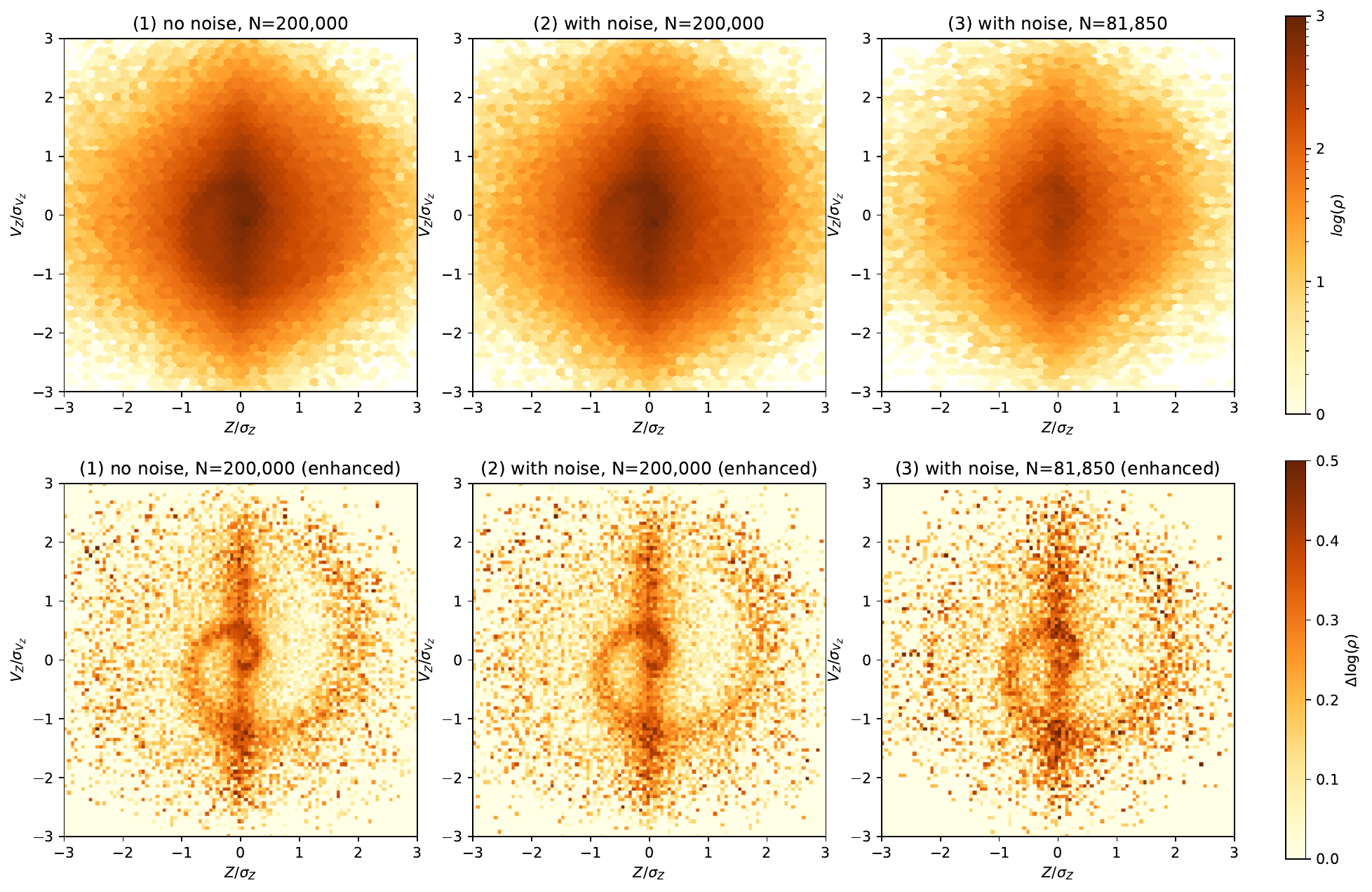}
  \caption{A comparison of Gaia-like phase spiral visibility under different noise levels and sample sizes. Panels in the top row show hexbin maps: (1) noise-free, fully sampled; (2) with noise, fully sampled; (3) with noise, real sample size. Panels in the bottom row show the corresponding enhanced density maps. The real sample size is 81,850 stars which is consistent with the sample size of the first panel in Fig.~\ref{fig:3_1}.}
  \label{fig:contra}
\end{figure*}

\subsection{Simulation for the youngest age bin: reproducing a Gaia snail structure}
\label{subsec:simulation}
The above results reveal the snail feature is less prominent in the youngest age bin ($0.0 < \tau < 1.3\ \mathrm{Gyr}$), consistently in the number density, $V_R$, and $V_\phi$ maps. There could be two possible explanations: (1) a true lack of snail signal in these very young stars, (2) the snail exists but falls below the detection threshold due to the observation noise of limited sample size. To further assess these two scenarios, we first simulate an idealized one-armed snail in the $Z-V_Z$ plane, where the snail amplitude in the simulation is comparable to or weaker than the real snail pattern, then add the same observational noise and the same sample size as in our youngest bin. If the simulated snail survives these effects and remains visible, then the absence of a spiral in the real data is probably genuine.

To this end, we construct an idealized spiral in the $Z-V_Z$ plane. We focus on the dynamically cold stars that have properties similar to those of the youngest stars. We assume that the vertical position $Z$ of the youngest stars follows an exponential distribution with a scale height of $h_Z = 280\ \mathrm{pc}$, corresponding to the solar MAP in the solar neighborhood reported by \citet{2021ApJ...912..106Y}, while the vertical velocity follows a Gaussian distribution, $V_Z \sim \mathcal{N}(0, \sigma_{V_Z})$, with $\sigma_{V_Z} = 8.6\ \mathrm{km\ s^{-1}}$ \citep{yu_agevelocity_2018}.
Monte Carlo samples are then drawn from the above distributions. To place the position and velocity coordinates on comparable dimensionless scales, we normalize them as $Z'=Z/\sigma_Z$ and $V_Z'=V_Z/\sigma_{V_Z}$, where $\sigma_Z$ and $\sigma_{V_Z}$ denote the standard deviations of the simulated stellar distribution in $Z$ and $V_Z$, respectively. We then transform the normalized phase-space coordinates into a polar coordinate system, providing a convenient framework for constructing the spiral morphology.

\begin{align}
\tilde{r} &= \sqrt{{Z'}^2 + {{V_Z}'}^2},\\
\phi &= \arctan(\frac{{V_Z}'}{Z'}).
\end{align}

To imprint a spiral morphology, we prescribe the angular location of the spiral ridge as a function of phase-space radius. We select $10 \%$ of stars and wind them towards a prescribed main snail $\phi_{\mathrm{arm}}(\tilde{r})$, which is given by

\begin{equation}
\phi_{\mathrm{arm}}(\tilde{r}) = \phi_0 +o\cdot \beta\cdot \ln(1+\frac{\tilde{r}}{r_0}),
\end{equation}
where $\phi_0$ is a constant that sets the overall angular position of the spiral (we adopt $\phi_0 = \pi$), $o=\pm1$ controls the winding direction of the snail (we adopt $o = 1$), and $r_0$ is an inner scale radius that sets the winding behavior near the center and prevents the snail from diverging at $\tilde{r} = 0$. The winding coefficient $\beta$ is chosen such that the spiral completes $N$ turns within the adopted radial range. 

\begin{equation}
    \beta = \frac{2\pi N}{\ln(1+r_{\mathrm {edge}}/r_0)}
\end{equation}

Here, $N$ denotes the total number of the spiral turns from the center ($r_0$) to the outer boundary of the constructed spiral ($r_{\mathrm{edge}}$). We adopt $N=1.8$, $r_0=0.25$, and $r_{\mathrm{edge}}=3.0$ in the normalized phase-space coordinates.

To assess how observational uncertainties may blur the visibility of the phase spiral, we introduce Gaussian observational errors in both $Z$ and $V_Z$. These errors are modeled after the uncertainties of the observational stars and vary with vertical position $|Z|$. Specifically, the $Z$-dependent errors, $\sigma_{Z,\mathrm{err}}(|Z|)$ and $\sigma_{V_Z,\mathrm{err}}(|Z|)$, are assigned based on the median uncertainties of stars in each $|Z|$ bin from the combined sample of the two observational datasets described above. We bin the combined sample in $|Z|$ from 0 to 1.0~kpc with 25 bins, and for each bin calculate the median values of $\sigma_{Z,\mathrm{err}}$ and $\sigma_{V_Z,\mathrm{err}}$. These median values are then interpolated to assign $Z$-dependent errors to each simulated star based on its $|Z|$ coordinate.

Fig.~\ref{fig:contra} illustrates how observational noise and reduced sample size affect the visibility of the simulated snail. Even after adding observational noise and reducing the sample size, which slightly blurs the pattern, the simulated snail remains clearly detectable compared with the noise-free, full-sample case. This is further confirmed by the enhanced images, in which the spiral pattern remains clearly visible.
We further assessed the impact of sample size by downsampling the other older age bins that exhibit a clear snail feature to match the sample size of the youngest bin. The snail remains clearly visible in all these bins except the oldest, whose dynamically hotter orbits reduce the contrast of the spiral structure and make it more difficult to detect (see Appendix~\ref{test}). An additional test using the 3-5~Gyr age bin shows that the snail becomes barely detectable when the sample size is reduced to approximately 20,000 stars (see Appendix~\ref{test}). The youngest bin contains substantially more stars than this threshold. These tests indicate that the sample size of the youngest bin is sufficient to detect a clear snail feature if one were present with a prominence comparable to that in the neighboring older age bins. Therefore, the near absence of a snail signature in the youngest stellar population in Fig.~\ref{fig:3_1} is unlikely to be caused by insufficient sample size, but instead suggests that this population does not exhibit a significant snail feature.

\subsection{Discussions and implications}
\label{subsec:disc}
The age-dependent behavior of the Gaia snail presented in Section~\ref{subsec:snailage} provides a new diagnostic for distinguishing between different perturbation scenarios. Here we discuss the implications of this age dependence for different perturbation sources. We first consider internal perturbations from the Galactic bar and spiral arms. If such long-lived internal perturbations are responsible for the snail, a detectable signal would be expected to exist in the youngest stellar sample. However, our results shows that the snail feature is significantly less prominent in the youngest stellar population ($0.0 < \tau < 1.3\ \mathrm{Gyr}$). The weak snail signal places a constraint on scenarios in which internal perturbations are responsible for the snail signal in the youngest stars. In addition, it has been argued that persistent spirals or bars rotating with a fixed pattern speed can not give rise to phase spirals \citep{banik_comprehensive_2023}. Therefore, internal perturbations are less favored as the dominant driver, as they face both observational and theoretical challenges. We now turn to external scenarios. The most popular impulsive trigger is the passage of the Sagittarius dwarf galaxy through the Galactic disk. \citet{2020NatAs...4..965R} shows that the most recent passage occurred around $\tau \sim 1 \  \mathrm{Gyr}$ ago, which is consistent with our finding that the snail becomes prominent around stellar ages of $\tau \sim 1.3 \  \mathrm{Gyr}$. 
An alternative perturbation that has been widely discussed recently is the ubiquitous population of dark subhalos \citep{tremaine_origin_2023}. 
Recent pulsar-timing observations have provided tentative evidence for a dark matter subhalo in the solar neighbourhood \citep{29xz-nt5z}, raising the possibility that such objects may contribute to the formation of the Gaia snail. The observed age dependence of the snail may provide further constraints on this scenario. \citet{tremaine_origin_2023} predicted an apparent dynamical age of approximately $0.5\ \mathrm{Gyr}$ for the snail and suggested that such structures would be erased within roughly $1\ \mathrm{Gyr}$ by gravitational scattering from giant molecular clouds and other small-scale structures. In our sample, the snail first becomes clearly detectable in stars aged $1.3 < \tau < 2.0\ \mathrm{Gyr}$. However, this stellar-age threshold does not necessarily reflect the time elapsed since the perturbation, as these older stars could have responded to a much more recent event, potentially occurring only $\sim0.8\ \mathrm{Gyr}$ ago.
Consequently, our results do not rule out a dark matter subhalo origin. Even with a sample of more than 4.4 million stars, the current uncertainties in stellar ages and the age-dependent detectability of the snail prevent us from reliably constraining the timing of the perturbation, particularly within the past $\sim1.3\ \mathrm{Gyr}$. More precise stellar ages, together with a better understanding of the age-dependent dynamical response and subsequent phase mixing, are needed to place stronger constraints on this scenario.

Previous studies have also investigated the age dependence of the phase spiral. 
\citet{tian_time_2018} performed one of the earliest age-dependent studies of the Galactic phase spiral and reported that the snail signal becomes apparent in young stellar populations and gradually weakens toward older ages, becoming difficult to identify beyond $\sim 6$ Gyr. Our results generally support the age-dependent evolution of the phase spiral. However, comparing with their work, we do not detect a clear snail signal in the youngest population ($0 < \tau < 1.3\ \mathrm{Gyr}$), while a weak but still recognizable spiral remains visible in our oldest bin ($8 < \tau < 13\ \mathrm{Gyr}$). 
This difference may partly reflect differences in the methods used to identify the snail feature and in sample sizes between the two studies. First, \citet{tian_time_2018} identified the snail feature primarily from variations in the one-dimensional profiles of $\langle V_R\rangle$--$\langle V_{\phi}\rangle$ across selected age slices, together with the morphology of the phase-space distribution. However, the variations in these one-dimensional velocity profiles are relatively noisy, particularly in the two youngest age bins, and do not provide an unambiguous signature of the snail feature on their own. In contrast, our analysis identifies the spiral morphology in enhanced two-dimensional phase-space density maps and further quantifies the signal using Fourier analysis.
Second, sample size may affect the detectability of the snail feature, particularly when the signal is weak. The youngest age bin of \citet{tian_time_2018} contains 19,005 stars, compared with 82,784 stars in our youngest bin before applying the plotting limits ($|Z/\sigma_Z|<3$ and $|V_Z/\sigma_{V_Z}|<3$). Our downsampling test using stars aged \(3\)--\(5\ \mathrm{Gyr}\) shows that the spiral is only marginally recognizable with approximately 20,000 stars (see Appendix~\ref{test}). Although this result is based on an older stellar population, it provides an empirical benchmark for assessing the impact of sample size, with the required sample size depending on the prominence of the signal. The youngest bin of \citet{tian_time_2018} is therefore close to this empirical limit, suggesting that even if the snail signal is present, it would be difficult to detect reliably with their sample size. For older stellar populations, detecting the snail feature is more challenging because these populations are dynamically hotter, reducing the contrast of the spiral structure in phase space. Reliable detection in these populations may therefore require substantially larger samples. The older age bins of \citet{tian_time_2018} contain roughly an order of magnitude fewer stars than ours, which may further hinder the detection of the weaker signal. By contrast, our analysis detects the snail signal even in populations older than \(8\ \mathrm{Gyr}\), demonstrating that it remains detectable at old ages when sufficiently large samples and an appropriate detection method are used.
Using N-body simulations, \citet{2019MNRAS.485.3134L} show that the snail feature induced by the Sagittarius impacts can also be present in young stellar populations. Although we do not visually identify a clear snail structure in the youngest bin of our sample, a weak signal may still be present but difficult to visually distinguish.
\citet{bland-hawthorn_galah_2019} reported that for $V_\phi$ distribution in the $Z-V_Z$ plane, the inner ``hook'' feature of the phase spiral is more prominent in younger stellar populations, while the central region becomes less distinct for older stars. Our $V_\phi$ map showed a similar behavior: the ``hook'' feature is more clearly visible in the younger age bins, whereas the central region become more filled in the oldest age bins.
More recently, \citet{2025MNRAS.537.3066A} investigated the vertical phase-space distribution of open clusters and found that the youngest populations (younger than $\sim30$ Myr) exhibit an approximately linear $Z$--$V_Z$ relation, while older clusters gradually develop spiral- or ellipse-like structures. Although their study probes much younger stellar populations than ours, it likewise supports the picture that vertical phase-space structures emerge progressively as stellar populations evolve after a perturbation.

Beyond constraining the origin and timing of the perturbation, the Gaia snail also exhibits interesting morphological differences when traced by different kinematic quantities. As shown in Fig.~\ref{fig:fourierall}, there is a significant delay as mentioned in Section~\ref{subsec:FA}, i.e. the snail signature in the radial velocity component persists longer than in other kinematic quantities. This can be understood because the coupling between radial and vertical motions takes longer time to establish itself, leading to a delayed emergence of the $V_R$ color-coded signal relative to the number density and azimuthal velocity responses \citep{frankel_vertical_2023}.

It is also worth noting that the visual prominence of the snail pattern in the enhanced maps does not directly correspond to the Fourier amplitude. Since each panel is enhanced independently by subtracting its own smoothed background, the contrast of the spiral structure is optimized separately for each age population. Therefore, an apparently clearer spiral structure in older populations does not necessarily correspond to a larger value $\langle m_1/m_0\rangle$. In contrast, the Fourier amplitude quantifies the strength of the $m=1$ mode in the phase-space distribution, which can decrease as the spiral becomes more tightly wound and diluted in dynamically hotter populations. In addition, the measured Fourier signal can be affected by the sample size, as illustrated by the comparable amplitudes in the third and fourth age bins with larger numbers of stars, while lower values in bins with fewer stars may partly arise from sampling fluctuations.

We have also verified that the observed age dependence persists when adopting a narrower radial selection, indicating that it is unlikely to be caused by radial variations of the phase spiral within the solar neighborhood.

Several limitations of the present study should be noted. The typical relative age uncertainty of our sample is approximately 25\%, which limits the effective age resolution and may blur the age-dependent evolution of the snail structure. In addition, the limited numbers of stars at the youngest and oldest ends of our sample restrict our ability to further subdivide these populations. These limitations mean that, although our results reveal an age dependence in the prominence of the snail structure, they do not yet allow us to place precise constraints on the timing of the perturbation or to distinguish definitively between different perturbation scenarios. Larger samples, particularly of young stars, together with improved age estimates from future data releases such as Gaia DR4, will be important for overcoming these limitations.

   \section{Conclusions}
\label{sec:con} 
In this Letter, we construct a stellar sample of 4.4 million stars with full 6D phase-space information and precise age estimates, combining complementary data sets to achieve broad age coverage. Using this combined sample, we report the morphological evolution of the $Z$--$V_Z$ phase-space snail pattern with increasing stellar age. We quantify this evolution with Fourier analysis and a forward simulation, which together allowed us to identify the presence, persistent, and eventually fading of the Gaia snail across the stellar age. Our main conclusions are summarized below:

\begin{itemize}[noitemsep, topsep=2pt]
    \item The Gaia snail exhibits a clear age dependence. We noticed that, Gaia snail gradually emerges in stars aged between $1.3 < \tau < 3.0\ \mathrm{Gyr}$, becomes more tightly wound as the age increase, and is partially erased in the oldest stars. The emergence of the snail is supported not only by direct inspection of the $Z-V_Z$ morphology, but also by our quantitative Fourier analysis.
    The emergence of the phase-space spiral above a certain stellar age suggests that the perturbation occurred within the past $1.3\ \mathrm{Gyr}$.
    \item We detect the snail signal in the oldest stars ($8.0 < \tau < 13.0\ \mathrm{Gyr}$), although the morphology of the snail becomes less distinct compared with the snail of younger stars. Such feature was not clearly detected in the previous studies due to their limited sample size. The presence of the Gaia snail here suggest that the dynamical imprint of the perturbation can survive even in the oldest stars where the snail pattern becomes increasingly diluted.
    \item Our forward modeling shows that the weak snail signal in the youngest stars is unlikely to be solely caused by observational uncertainties or limited sample size. By simulating a snail with the same noise and sample size as the youngest age bin, we find that the snail remains detectable under these conditions. This indicates that the weak snail feature in stars younger than $1.3\ \mathrm{Gyr}$ is unlikely to be solely caused by the observational noise and limited sampling. Our result provides a possible constraint of less than $1.3\ \mathrm{Gyr}$ on the timing of the perturbation event.
\end{itemize}

Further observational evidence and complementary simulation are required to strengthen this interpretation.

\section*{Acknowledgments}
Y.H. acknowledges the support from the National Key R\&D Programme of China (grant No. 2025YFF0510603), the National Science Foundation of China (NSFC grant No. 12422303), and the Fundamental Research Funds for the Central Universities (grant Nos. 118900M122, E5EQ3301X2, and E4EQ3301X2). 

ZYL is supported by the National Natural Science Foundation of China under grant Nos. 12233001, 12533004, by  the National Key R\&D Program of China under grant No. 2024YFA1611602, and by a Shanghai Natural Science Research Grant (24ZR1491200).

This work has made use of data from the Guo Shou Jing Telescope (the Large Sky Area Multi-Object Fiber Spectroscopic Telescope, LAMOST), operated and managed by National Astronomical Observatories, Chinese Academy of Sciences. This work has also made use of data from the European Space Agency (ESA) mission {\it Gaia} (\url{https://www.cosmos.esa.int/gaia}), processed by the {\it Gaia} Data Processing and Analysis Consortium (DPAC, \url{https://www.cosmos.esa.int/web/gaia/dpac/consortium}). Funding for the DPAC has been provided by national institutions, in particular the institutions participating in the {\it Gaia} Multilateral Agreement.

\FloatBarrier

\bibliographystyle{aasjournal} 
\bibliography{refs}

@article{collaboration_gaia_2016,
    author = {Collaboration, Gaia},
	title = {The {Gaia} mission},
    journal = {Astronomy \& Astrophysics},
	volume = {595},
    pages = {A1},
    year = {2016},
    doi = {10.1051/0004-6361/201629272},
	url = {http://arxiv.org/abs/1609.04153},
}

@article{tremaine_geometry_1999,
    author = {Tremaine, S.},
	title = {The geometry of phase mixing},
	volume = {307},
	url = {http://arxiv.org/abs/astro-ph/9812146},
	doi = {10.1046/j.1365-8711.1999.02690.x},
	journal = {Monthly Notices of the Royal Astronomical Society},
	year = {1999},
	pages = {877--883},
}

@article{antoja_dynamically_2018,
    author = {Antoja, T. and Helmi, A. and Romero-Gomez, M. and Katz, D. and Babusiaux, C. and Drimmel, R. and Evans, D. W. and Figueras, F. and Poggio, E. and Reyle, C. and Robin, A. C. and Seabroke, G. and Soubiran, C.},
	title = {A dynamically young and perturbed {Milky} {Way} disk},
	volume = {561},
	issn = {0028-0836, 1476-4687},
	url = {http://arxiv.org/abs/1804.10196},
	doi = {10.1038/s41586-018-0510-7},
	journal = {Nature},
	month = sep,
	year = {2018},
	pages = {360--362},
}

@article{grand_ever-present_2023,
    author = {Grand, Robert J. J. and Pakmor, Rüdiger and Fragkoudi, Francesca and Gómez, Facundo A. and Trick, Wilma and Simpson, Christine M. and Voort, Freeke van de and Bieri, Rebekka},
	title = {An ever-present \${Gaia}\$ snail shell triggered by a dark matter wake},
	journal = {Monthly Notices of the Royal Astronomical Society},
	year = {2023},
    volume = {524},
    number = {1},
	pages = {801--816},
    doi = {10.1093/mnras/stad1969},
	url = {http://arxiv.org/abs/2211.08437},
}

@article{alinder_limitations_2024,
    author = {Alinder, Simon and McMillan, Paul and Bensby, Thomas},
	title = {Limitations and rotation of the two-armed phase spiral in the {Milky} {Way} stellar disc},
	volume = {690},
	url = {http://arxiv.org/abs/2407.04286},
	doi = {10.1051/0004-6361/202451387},
	journal = {Astronomy \& Astrophysics},
	year = {2024},
	pages = {A15},
}

@article{bennett_exploring_2022,
	author = {Bennett, Morgan and Bovy, Jo and Hunt, Jason A. S.},
	title = {Exploring the {Sgr}-{Milky}-{Way}-disc interaction using high resolution {N}-body simulations},
	volume = {927},
	issn = {0004-637X, 1538-4357},
	url = {http://arxiv.org/abs/2107.08055},
	doi = {10.3847/1538-4357/ac5021},
	language = {en},
	number = {1},
	journal = {The Astrophysical Journal},
	month = mar,
	year = {2022},
	note = {arXiv:2107.08055 [astro-ph]},
	pages = {131},
}

@article{hunt_multiple_2022,
    author = {Hunt, Jason A. S. and Price-Whelan, Adrian M. and Johnston, Kathryn V. and Darragh-Ford, Elise},
	title = {Multiple phase spirals suggest multiple origins in {Gaia} {DR3}},
	volume = {516},
	issn = {1745-3925, 1745-3933},
	url = {http://arxiv.org/abs/2206.06125},
	doi = {10.1093/mnrasl/slac082},
	number = {1},
	journal = {Monthly Notices of the Royal Astronomical Society: Letters},
	year = {2022},
	note = {arXiv:2206.06125 [astro-ph]},
	pages = {L7--L11},
}

@article{tremaine_origin_2023,
	author = {Tremaine, Scott and Frankel, Neige and Bovy, Jo},
	title = {The origin and fate of the {Gaia} phase-space snail},
	volume = {521},
	url = {http://arxiv.org/abs/2212.11990},
	doi = {10.1093/mnras/stad577},
	number = {1},
	journal = {Monthly Notices of the Royal Astronomical Society},
	month = mar,
	year = {2023},
	note = {arXiv:2212.11990 [astro-ph]},
	pages = {114--123},
}

@article{tian_time_2018,
	author = {Tian, Hai-Jun and Liu, Chao and Wu, Yue and Xiang, Mao-Sheng and Zhang, Yong},
	title = {Time stamps of vertical phase mixing in the {Galactic} disk from {LAMOST}-{Gaia} stars},
	volume = {865},
	url = {http://arxiv.org/abs/1809.06510},
	doi = {10.3847/2041-8213/aae1f3},
	number = {2},
	journal = {The Astrophysical Journal Letters},
	year = {2018},
	note = {arXiv:1809.06510 [astro-ph]},
	pages = {L19},
}

@article{bailer-jones_estimating_2021,
	author = {Bailer-Jones, C. A. L. and Rybizki, J. and Fouesneau, M. and Demleitner, M. and Andrae, R.},
	title = {Estimating distances from parallaxes. {V}: {Geometric} and photogeometric distances to 1.47 billion stars in {Gaia} {Early} {Data} {Release} 3},
	volume = {161},
	shorttitle = {Estimating distances from parallaxes. {V}},
	url = {http://arxiv.org/abs/2012.05220},
	doi = {10.3847/1538-3881/abd806},
	number = {3},
	journal = {The Astronomical Journal},
	month = mar,
	year = {2021},
	note = {arXiv:2012.05220 [astro-ph]},
	pages = {147},
}

@article{sun_exploring_2024,
	title = {Exploring the {Stellar} {Rotation} of {Early}-type {Stars} in the {LAMOST} {Medium}-resolution {Survey}. {III}. {Evolution}},
	volume = {689},
	issn = {0004-6361, 1432-0746},
	url = {http://arxiv.org/abs/2406.18268},
	doi = {10.1051/0004-6361/202450628},
	urldate = {2025-08-21},
	journal = {Astronomy \& Astrophysics},
	author = {Sun, Weijia and Chiappini, Cristina},
	month = sep,
	year = {2024},
	note = {arXiv:2406.18268 [astro-ph]},
	pages = {A141},
}

@article{li_dissecting_2020,
	author = {Li, Zhao-Yu and Shen, Juntai},
	title = {Dissecting the {Phase} {Space} {Snail} {Shell}},
	volume = {890},
	issn = {0004-637X, 1538-4357},
	url = {http://arxiv.org/abs/1904.03314},
	doi = {10.3847/1538-4357/ab6b21},
	number = {1},
	urldate = {2025-08-08},
	journal = {The Astrophysical Journal},
	month = feb,
	year = {2020},
	note = {arXiv:1904.03314 [astro-ph]},
	pages = {85},
}

@article{yu_agevelocity_2018,
	author = {Yu, Jincheng and Liu, Chao},
	title = {The age–velocity dispersion relation of the {Galactic} discs from {LAMOST}–{Gaia} data},
	volume = {475},
	issn = {0035-8711, 1365-2966},
	url = {http://academic.oup.com/mnras/article/475/1/1093/4733293},
	doi = {10.1093/mnras/stx3204},
	language = {en},
	number = {1},
	journal = {Monthly Notices of the Royal Astronomical Society},
	month = mar,
	year = {2018},
	pages = {1093--1103},
}

@article{khoperskov_echo_2019,
	title = {The echo of the bar buckling: {Phase}-space spirals in \textit{{Gaia}} {Data} {Release} 2},
	volume = {622},
	copyright = {https://www.edpsciences.org/en/authors/copyright-and-licensing},
	issn = {0004-6361, 1432-0746},
	shorttitle = {The echo of the bar buckling},
	url = {https://www.aanda.org/10.1051/0004-6361/201834707},
	doi = {10.1051/0004-6361/201834707},
	urldate = {2025-11-21},
	journal = {Astronomy \& Astrophysics},
	author = {Khoperskov, Sergey and Di Matteo, Paola and Gerhard, Ortwin and Katz, David and Haywood, Misha and Combes, Françoise and Berczik, Peter and Gomez, Ana},
	month = feb,
	year = {2019},
	pages = {L6},
}

@article{gilman_dark_2025,
	title = {Dark {Galactic} {Subhalos} and the {Gaia} {Snail}},
	volume = {980},
	issn = {0004-637X, 1538-4357},
	url = {https://iopscience.iop.org/article/10.3847/1538-4357/ada963},
	doi = {10.3847/1538-4357/ada963},
	number = {1},
	urldate = {2025-08-25},
	journal = {The Astrophysical Journal},
	author = {Gilman, Daniel and Bovy, Jo and Frankel, Neige and Benson, Andrew},
	month = feb,
	year = {2025},
	pages = {24},
}

@article{huang_determination_2015,
	title = {Determination of the {Local} {Standard} of {Rest} using the {LSS}-{GAC} {DR1}},
	volume = {449},
	issn = {1365-2966, 0035-8711},
	url = {http://arxiv.org/abs/1501.07095},
	doi = {10.1093/mnras/stv204},
	number = {1},
	urldate = {2025-11-24},
	journal = {Monthly Notices of the Royal Astronomical Society},
	author = {Huang, Yang and Liu, Xiaowei and Yuan, Haibo and Xiang, Maosheng and Huo, Zhiying and Chen, Bingqiu and Zhang, Yong and Hou, Yonghui},
	month = may,
	year = {2015},
	note = {arXiv:1501.07095 [astro-ph]},
	pages = {162--174},
}

@article{zhou_circular_2023,
	title = {The {Circular} {Velocity} {Curve} of the {Milky} {Way} from 5 to 25 kpc using luminous red giant branch star},
	volume = {946},
	issn = {0004-637X, 1538-4357},
	url = {http://arxiv.org/abs/2212.10393},
	doi = {10.3847/1538-4357/acadd9},
	number = {2},
	urldate = {2025-11-24},
	journal = {The Astrophysical Journal},
	author = {Zhou, Yuan and Li, Xinyi and Huang, Yang and Zhang, Huawei},
	month = apr,
	year = {2023},
	note = {arXiv:2212.10393 [astro-ph]},
	pages = {73},
}

@article{banik_comprehensive_2023,
	title = {A {Comprehensive} {Perturbative} {Formalism} for {Phase} {Mixing} in {Perturbed} {Disks}. {II}. {Phase} {Spirals} in an {Inhomogeneous} {Disk} {Galaxy} with a {Nonresponsive} {Dark} {Matter} {Halo}},
	volume = {952},
	issn = {0004-637X, 1538-4357},
	url = {https://iopscience.iop.org/article/10.3847/1538-4357/acd641},
	doi = {10.3847/1538-4357/acd641},
	number = {1},
	urldate = {2025-11-24},
	journal = {The Astrophysical Journal},
	author = {Banik, Uddipan and Van Den Bosch, Frank C. and Weinberg, Martin D.},
	month = jul,
	year = {2023},
	pages = {65},
}

@article{juric_milky_2008,
	title = {The {Milky} {Way} {Tomography} with {SDSS}. {I}. {Stellar} {Number} {Density} {Distribution}},
	volume = {673},
	issn = {0004-637X, 1538-4357},
	url = {https://iopscience.iop.org/article/10.1086/523619},
	doi = {10.1086/523619},
	language = {en},
	number = {2},
	urldate = {2025-11-25},
	journal = {The Astrophysical Journal},
	author = {Juri{\'c}, Mario and Ivezi{\'c}, {\v Z}eljko and Brooks, Alyson and Lupton, Robert H. and Schlegel, David and Finkbeiner, Douglas and Padmanabhan, Nikhil and Bond, Nicholas and Sesar, Branimir and Rockosi, Constance M. and Knapp, Gillian R. and Gunn, James E. and Sumi, Takahiro and Schneider, Donald P. and Barentine, J. C. and Brewington, Howard J. and Brinkmann, J. and Fukugita, Masataka and Harvanek, Michael and Kleinman, S. J. and Krzesinski, Jurek and Long, Dan and Neilsen, Jr., Eric H. and Nitta, Atsuko and Snedden, Stephanie A. and York, Donald G.},
	month = feb,
	year = {2008},
	pages = {864--914},
}

@ARTICLE{huang2024,
       author = {{Huang}, Yang and {Feng}, Qikang and {Khachaturyants}, Tigran and {Zhang}, Huawei and {Liu}, Jifeng and {Shen}, Juntai and {Beers}, Timothy C. and {Lu}, Youjun and {Wang}, Song and {Yuan}, Haibo},
        title = "{A slightly oblate dark matter halo revealed by a retrograde precessing Galactic disk warp}",
      journal = {Nature Astronomy},
         year = 2024,
        month = oct,
       volume = {8},
       number = {10},
        pages = {1294-1301},
          doi = {10.1038/s41550-024-02309-5},
archivePrefix = {arXiv},
       eprint = {2407.00319},
 primaryClass = {astro-ph.GA},
       adsurl = {https://ui.adsabs.harvard.edu/abs/2024NatAs...8.1294H}
}

@ARTICLE{collaboration_improved_2021,
       author = {{GRAVITY Collaboration} and {Abuter}, R. and {Amorim}, A. and {Baub{\"o}ck}, M. and {Berger}, J.~P. and {Bonnet}, H. and {Brandner}, W. and {Cl{\'e}net}, Y. and {Davies}, R. and {de Zeeuw}, P.~T. and {Dexter}, J. and {Dallilar}, Y. and {Drescher}, A. and {Eckart}, A. and {Eisenhauer}, F. and {F{\"o}rster Schreiber}, N.~M. and {Garcia}, P. and {Gao}, F. and {Gendron}, E. and {Genzel}, R. and {Gillessen}, S. and {Habibi}, M. and {Haubois}, X. and {Hei{\ss}el}, G. and {Henning}, T. and {Hippler}, S. and {Horrobin}, M. and {Jim{\'e}nez-Rosales}, A. and {Jochum}, L. and {Jocou}, L. and {Kaufer}, A. and {Kervella}, P. and {Lacour}, S. and {Lapeyr{\`e}re}, V. and {Le Bouquin}, J.-B. and {L{\'e}na}, P. and {Lutz}, D. and {Nowak}, M. and {Ott}, T. and {Paumard}, T. and {Perraut}, K. and {Perrin}, G. and {Pfuhl}, O. and {Rabien}, S. and {Rodr{\'\i}guez-Coira}, G. and {Shangguan}, J. and {Shimizu}, T. and {Scheithauer}, S. and {Stadler}, J. and {Straub}, O. and {Straubmeier}, C. and {Sturm}, E. and {Tacconi}, L.~J. and {Vincent}, F. and {von Fellenberg}, S. and {Waisberg}, I. and {Widmann}, F. and {Wieprecht}, E. and {Wiezorrek}, E. and {Woillez}, J. and {Yazici}, S. and {Young}, A. and {Zins}, G.},
        title = "{Improved GRAVITY astrometric accuracy from modeling optical aberrations}",
      journal = {\aap},
         year = 2021,
        month = mar,
       volume = {647},
          eid = {A59},
        pages = {A59},
          doi = {10.1051/0004-6361/202040208},
archivePrefix = {arXiv},
       eprint = {2101.12098},
 primaryClass = {astro-ph.GA},
       adsurl = {https://ui.adsabs.harvard.edu/abs/2021A&A...647A..59G}
}

@article{wang_spatial_2023,
	title = {Spatial metallicity variations of mono-temperature stellar populations revealed by early-type stars in {LAMOST}},
	volume = {674},
	copyright = {https://creativecommons.org/licenses/by/4.0},
	issn = {0004-6361, 1432-0746},
	url = {https://www.aanda.org/10.1051/0004-6361/202245761},
	doi = {10.1051/0004-6361/202245761},
	urldate = {2026-02-08},
	journal = {Astronomy \& Astrophysics},
	author = {Wang, Chun and Yuan, Haibo and Xiang, Maosheng and Ting, Yuan-Sen and Huang, Yang and Liu, Xiaowei},
	month = jun,
	year = {2023},
	pages = {A129},
}

@article{chen_intuitive_2019,
	title = {An intuitive {3D} map of the {Galactic} warp's precession traced by classical {Cepheids}},
	volume = {3},
	issn = {2397-3366},
	url = {http://arxiv.org/abs/1902.00998},
	doi = {10.1038/s41550-018-0686-7},
	number = {4},
	urldate = {2026-04-21},
	journal = {Nature Astronomy},
	author = {Chen, Xiaodian and Wang, Shu and Deng, Licai and Grijs, Richard de and Liu, Chao and Tian, Hao},
	month = feb,
	year = {2019},
	note = {arXiv:1902.00998 [astro-ph]},
	pages = {320--325},
	
}

@article{xu_rings_2015,
	title = {Rings and {Radial} {Waves} in the {Disk} of the {Milky} {Way}},
	volume = {801},
	issn = {1538-4357},
	url = {http://arxiv.org/abs/1503.00257},
	doi = {10.1088/0004-637X/801/2/105},
	number = {2},
	urldate = {2025-12-22},
	journal = {The Astrophysical Journal},
	author = {Xu, Yan and Newberg, Heidi Jo and Carlin, Jeffrey L. and Liu, Chao and Deng, Licai and Li, Jing and Schönrich, Ralph and Yanny, Brian},
	month = mar,
	year = {2015},
	note = {arXiv:1503.00257 [astro-ph]},
	pages = {105},
}

@article{antoja_origin_2008,
	title = {Origin and evolution of moving groups: {I}. {Characterization} in the observational kinematic-age-metallicity space},
	volume = {490},
	issn = {0004-6361, 1432-0746},
	shorttitle = {Origin and evolution of moving groups},
	url = {http://www.aanda.org/10.1051/0004-6361:200809519},
	doi = {10.1051/0004-6361:200809519},
	number = {1},
	urldate = {2026-01-08},
	journal = {Astronomy \& Astrophysics},
	author = {Antoja, T. and Figueras, F. and Fernández, D. and Torra, J.},
	month = oct,
	year = {2008},
	pages = {135--150},
}

@article{bland-hawthorn_galah_2019,
	title = {The {GALAH} survey and {Gaia} {DR2}: dissecting the stellar disc's phase space by age, action, chemistry and location},
	volume = {486},
	issn = {0035-8711, 1365-2966},
	shorttitle = {The {GALAH} survey and {Gaia} {DR2}},
	url = {http://arxiv.org/abs/1809.02658},
	doi = {10.1093/mnras/stz217},
	number = {1},
	urldate = {2026-04-22},
	journal = {Monthly Notices of the Royal Astronomical Society},
	author = {Bland-Hawthorn, Joss and Sharma, Sanjib and Tepper-Garcia, Thor and Binney, James and Freeman, Ken and Hayden, Michael and Kos, Janez and Silva, Gayandhi De and Ellis, Simon and Khanna, Shourya and Lewis, Geraint and Asplund, Martin and Buder, Sven and Casey, Andrew and D'Orazi, Valentina and Duong, Ly and Lin, Jane and Lind, Karin and Martell, Sarah and Ness, Melissa and Simpson, Jeff and Zucker, Daniel and Zwitter, Tomaz and Kafle, Prajwal and Quillen, Alice and Ting, Yuan-Sen and Wyse, Rosie},
	month = jun,
	year = {2019},
	note = {arXiv:1809.02658 [astro-ph]},
	pages = {1167--1191},
}

@ARTICLE{2020NatAs...4..965R,
       author = {{Ruiz-Lara}, Tom{\'a}s and {Gallart}, Carme and {Bernard}, Edouard J. and {Cassisi}, Santi},
        title = "{The recurrent impact of the Sagittarius dwarf on the star formation history of the Milky Way}",
      journal = {Nature Astronomy},
         year = 2020,
        month = may,
       volume = {4},
        pages = {965-973},
          doi = {10.1038/s41550-020-1097-0},
archivePrefix = {arXiv},
       eprint = {2003.12577},
 primaryClass = {astro-ph.GA},
       adsurl = {https://scixplorer.org/abs/2020NatAs...4..965R}
}

@article{katz_gaia_2023,
	title = {\textit{{Gaia}} {Data} {Release} 3: {Properties} and validation of the radial velocities},
	volume = {674},
	copyright = {https://creativecommons.org/licenses/by/4.0},
	issn = {0004-6361, 1432-0746},
	shorttitle = {\textit{{Gaia}} {Data} {Release} 3},
	url = {https://www.aanda.org/10.1051/0004-6361/202244220},
	doi = {10.1051/0004-6361/202244220},
	language = {en},
	urldate = {2025-09-15},
	journal = {Astronomy \& Astrophysics},
	author = {Katz, D. and Sartoretti, P. and Guerrier, A. and Panuzzo, P. and Seabroke, G. M. and Thévenin, F. and Cropper, M. and Benson, K. and Blomme, R. and Haigron, R. and Marchal, O. and Smith, M. and Baker, S. and Chemin, L. and Damerdji, Y. and David, M. and Dolding, C. and Frémat, Y. and Gosset, E. and Janßen, K. and Jasniewicz, G. and Lobel, A. and Plum, G. and Samaras, N. and Snaith, O. and Soubiran, C. and Vanel, O. and Zwitter, T. and Antoja, T. and Arenou, F. and Babusiaux, C. and Brouillet, N. and Caffau, E. and Di Matteo, P. and Fabre, C. and Fabricius, C. and Fragkoudi, F. and Haywood, M. and Huckle, H. E. and Hottier, C. and Lasne, Y. and Leclerc, N. and Mastrobuono-Battisti, A. and Royer, F. and Teyssier, D. and Zorec, J. and Crifo, F. and Jean-Antoine Piccolo, A. and Turon, C. and Viala, Y.},
	month = jun,
	year = {2023},
	pages = {A5},
}

@article{gaia2023, author={{Gaia Collaboration}}, title={Gaia Data Release 3: Summary of the contents and survey properties}, journal={A\&A}, volume={674}, pages={A1}, year={2023}, doi={10.1051/0004-6361/202243940}}

@article{frankel_vertical_2023,
	title = {Vertical motion in the {Galactic} disc: unwinding the {Snail}},
	volume = {521},
	issn = {0035-8711, 1365-2966},
	shorttitle = {Vertical motion in the {Galactic} disc},
	url = {http://arxiv.org/abs/2212.11991},
	doi = {10.1093/mnras/stad908},
	number = {4},
	urldate = {2025-08-01},
	journal = {Monthly Notices of the Royal Astronomical Society},
	author = {Frankel, Neige and Bovy, Jo and Tremaine, Scott and Hogg, David W.},
	month = mar,
	year = {2023},
	note = {arXiv:2212.11991 [astro-ph]},
	pages = {5917--5926},
}

@article{binney_origin_2018,
	title = {The origin of the {Gaia} phase-plane spiral},
	volume = {481},
	issn = {0035-8711, 1365-2966},
	url = {http://arxiv.org/abs/1807.09819},
	doi = {10.1093/mnras/sty2378},
	number = {2},
	urldate = {2026-04-24},
	journal = {Monthly Notices of the Royal Astronomical Society},
	author = {Binney, James and Schoenrich, Ralph},
	month = dec,
	year = {2018},
	note = {arXiv:1807.09819 [astro-ph]},
	pages = {1501--1506},
}

@article{zhao_specclip_2026,
	title = {{SpecCLIP}: {Aligning} and {Translating} {Spectroscopic} {Measurements} for {Stars}},
	volume = {998},
	issn = {0004-637X},
	shorttitle = {{SpecCLIP}},
	url = {https://doi.org/10.3847/1538-4357/ae2c7e},
	doi = {10.3847/1538-4357/ae2c7e},
	language = {en},
	number = {2},
	urldate = {2026-05-13},
	journal = {The Astrophysical Journal},
	publisher = {The American Astronomical Society},
	author = {Zhao, Xiaosheng and Huang, Yang and Xue, Guirong and Kong, Xiao and Liu, Jifeng and Tang, Xiaoyu and Beers, Timothy C. and Ting, Yuan-Sen and Luo, A-Li},
	month = feb,
	year = {2026},
	pages = {189},
}

@ARTICLE{2020SciPy-NMeth,
  author  = {Virtanen, Pauli and Gommers, Ralf and Oliphant, Travis E. and
            Haberland, Matt and Reddy, Tyler and Cournapeau, David and
            Burovski, Evgeni and Peterson, Pearu and Weckesser, Warren and
            Bright, Jonathan and {van der Walt}, St{\'e}fan J. and
            Brett, Matthew and Wilson, Joshua and Millman, K. Jarrod and
            Mayorov, Nikolay and Nelson, Andrew R. J. and Jones, Eric and
            Kern, Robert and Larson, Eric and Carey, C J and
            Polat, {\.I}lhan and Feng, Yu and Moore, Eric W. and
            {VanderPlas}, Jake and Laxalde, Denis and Perktold, Josef and
            Cimrman, Robert and Henriksen, Ian and Quintero, E. A. and
            Harris, Charles R. and Archibald, Anne M. and
            Ribeiro, Ant{\^o}nio H. and Pedregosa, Fabian and
            {van Mulbregt}, Paul and {SciPy 1.0 Contributors}},
  title   = {{{SciPy} 1.0: Fundamental Algorithms for Scientific
            Computing in Python}},
  journal = {Nature Methods},
  year    = {2020},
  volume  = {17},
  pages   = {261--272},
  adsurl  = {https://rdcu.be/b08Wh},
  doi     = {10.1038/s41592-019-0686-2},
}

@ARTICLE{2021ApJ...912..106Y,
       author = {{Yu}, Zheng and {Li}, Ji and {Chen}, Bingqiu and {Huang}, Yang and {Jia}, Shuhua and {Xiang}, Maosheng and {Yuan}, Haibo and {Shi}, Jianrong and {Wang}, Chun and {Liu}, Xiaowei},
        title = "{Mapping the Galactic Disk with the LAMOST and Gaia Red Clump Sample. VII. The Stellar Disk Structure Revealed by the Mono-abundance Populations}",
      journal = {\apj},
         year = 2021,
        month = may,
       volume = {912},
       number = {2},
          eid = {106},
        pages = {106},
          doi = {10.3847/1538-4357/abf098},
archivePrefix = {arXiv},
       eprint = {2105.07151},
 primaryClass = {astro-ph.GA},
       adsurl = {https://ui.adsabs.harvard.edu/abs/2021ApJ...912..106Y}
}

@ARTICLE{2025MNRAS.542.1987T,
       author = {{Tepper-Garc{\'\i}a}, Thor and {Bland-Hawthorn}, Joss and {Bedding}, Timothy R. and {Federrath}, Christoph and {Agertz}, Oscar},
        title = "{Galactic seismology: can the Gaia 'phase spiral' co-exist with a clumpy, turbulent interstellar medium?}",
      journal = {\mnras},
         year = 2025,
        month = sep,
       volume = {542},
       number = {3},
        pages = {1987-2003},
          doi = {10.1093/mnras/staf1331},
archivePrefix = {arXiv},
       eprint = {2506.15059},
 primaryClass = {astro-ph.GA},
       adsurl = {https://ui.adsabs.harvard.edu/abs/2025MNRAS.542.1987T}
}

@ARTICLE{2026A&A...710A.120W,
       author = {{Wang}, Shuyu and {Brown}, Anthony G.~A. and {Debattista}, Victor P. and {Khachaturyants}, Tigran},
        title = "{Phase spirals induced by the gas warp}",
      journal = {\aap},
         year = 2026,
        month = jun,
       volume = {710},
          eid = {A120},
        pages = {A120},
          doi = {10.1051/0004-6361/202558812},
archivePrefix = {arXiv},
       eprint = {2604.06862},
 primaryClass = {astro-ph.GA},
       adsurl = {https://ui.adsabs.harvard.edu/abs/2026A&A...710A.120W}
}

@ARTICLE{2022MNRAS.510..154G,
       author = {{Garc{\'\i}a-Conde}, B. and {Roca-F{\`a}brega}, S. and {Antoja}, T. and {Ramos}, P. and {Valenzuela}, O.},
        title = "{Phase spirals in cosmological simulations of Milky Way-sized galaxies}",
      journal = {\mnras},
         year = 2022,
        month = feb,
       volume = {510},
       number = {1},
        pages = {154-160},
          doi = {10.1093/mnras/stab3417},
archivePrefix = {arXiv},
       eprint = {2111.12414},
 primaryClass = {astro-ph.GA},
       adsurl = {https://ui.adsabs.harvard.edu/abs/2022MNRAS.510..154G}
}

@ARTICLE{2025MNRAS.537.3066A,
       author = {{Alfaro}, Emilio J. and {S{\'a}nchez-Gil}, M. Carmen and {Elmegreen}, Bruce},
        title = "{Vertical kinematics of the young Galactic clusters}",
      journal = {\mnras},
         year = 2025,
        month = mar,
       volume = {537},
       number = {4},
        pages = {3066-3077},
          doi = {10.1093/mnras/staf155},
archivePrefix = {arXiv},
       eprint = {2501.05187},
 primaryClass = {astro-ph.GA},
       adsurl = {https://ui.adsabs.harvard.edu/abs/2025MNRAS.537.3066A}
}

@ARTICLE{2019MNRAS.485.3134L,
       author = {{Laporte}, Chervin F.~P. and {Minchev}, Ivan and {Johnston}, Kathryn V. and {G{\'o}mez}, Facundo A.},
        title = "{Footprints of the Sagittarius dwarf galaxy in the Gaia data set}",
      journal = {\mnras},
         year = 2019,
        month = may,
       volume = {485},
       number = {3},
        pages = {3134-3152},
          doi = {10.1093/mnras/stz583},
archivePrefix = {arXiv},
       eprint = {1808.00451},
 primaryClass = {astro-ph.GA},
       adsurl = {https://ui.adsabs.harvard.edu/abs/2019MNRAS.485.3134L}
}

@article{29xz-nt5z,
  title = {Constraints on a Dark Matter Subhalo Near the Sun from Pulsar Timing},
  author = {Chakrabarti, Sukanya and Chang, Philip and Profumo, Stefano and Craig, Peter},
  journal = {Phys. Rev. Lett.},
  volume = {136},
  issue = {4},
  pages = {041201},
  numpages = {8},
  year = {2026},
  month = {Jan},
  publisher = {American Physical Society},
  doi = {10.1103/29xz-nt5z},
  url = {https://link.aps.org/doi/10.1103/29xz-nt5z}
}

\appendix
\restartappendixnumbering

\section{Testing the effect of sample size}
\label{test}

The sample sizes vary substantially across age bins, with the
youngest bin containing relatively fewer stars than the older bins.
To test whether the observed age dependence of the Gaia snail
could be attributed to differences in sample size, we perform
the following downsampling tests.

\begin{figure}
    \centering
    \includegraphics[width=0.95\linewidth]{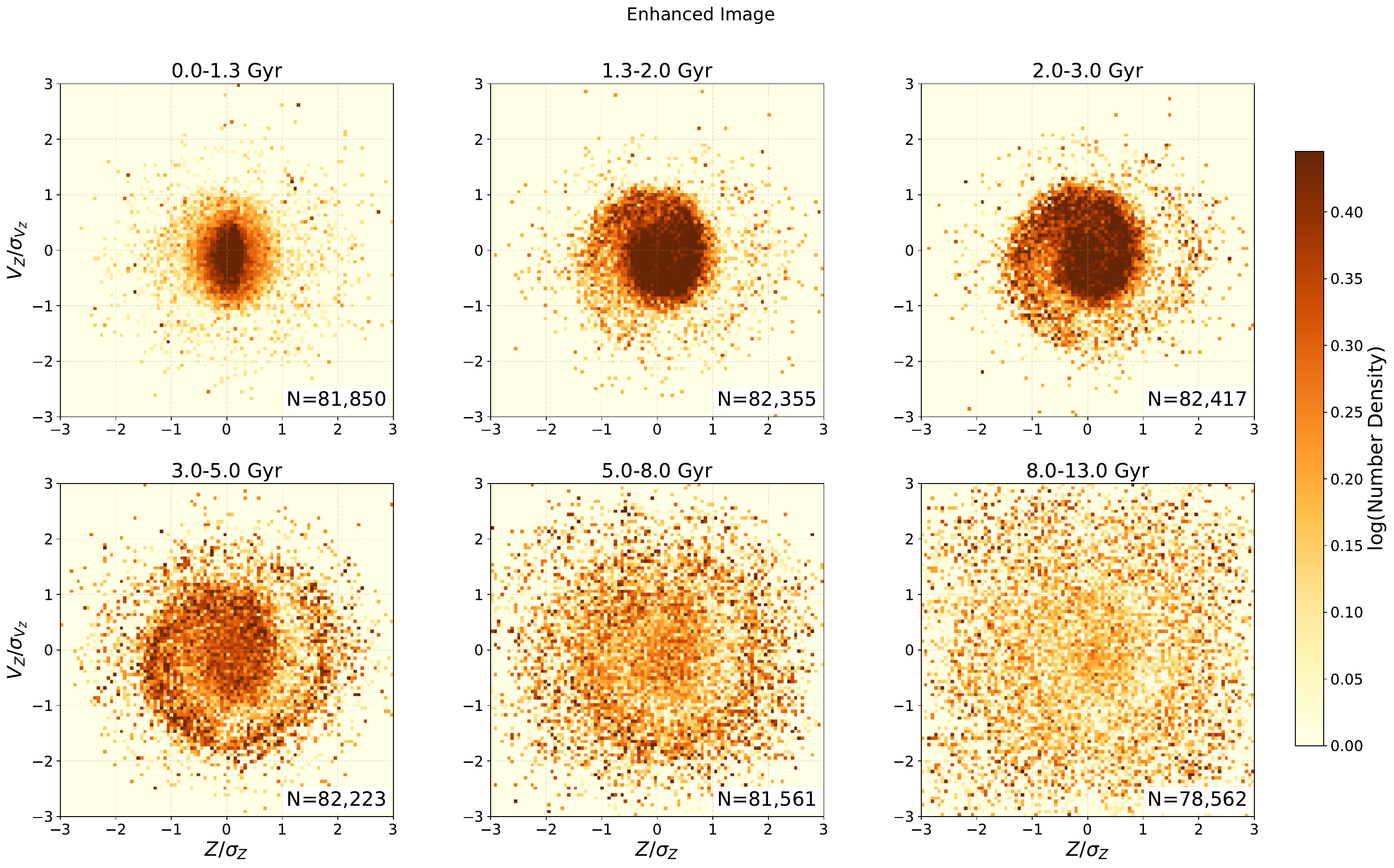}
  \caption{Enhanced $Z-V_Z$ distributions for different age bins after randomly downsampling the stellar samples to match the sample size of the youngest bin. For each age bin containing more than 82,784 stars, we randomly select $N = 82,784$ stars, matching the sample size of the youngest bin. The number of stars remaining after the $3\sigma$ selection is indicated in each panel.}
    \label{fig:app1}
\end{figure}

We randomly downsample each of the five older age bins to match
the sample size of the youngest bin, which contains 82,784 stars
before phase-space normalization. For each age bin, we use a fixed
random seed to ensure reproducibility. We then apply the same
phase-space normalization procedure as in the main analysis and
construct the corresponding enhanced density maps.
As shown in Figure~\ref{fig:app1}, the snail structures remain
clearly visible in most of the older age bins after their sample
sizes are reduced to match that of the youngest bin. The exception
is the oldest age bin, where the snail is less apparent. This may
reflect the dynamically hotter orbits of this population, which
make the signal more difficult to detect with a limited sample.
In contrast, no significant snail structure is apparent in the
youngest population. These results suggest that the absence of a
clear snail feature in the youngest bin cannot be explained solely
by its smaller sample size. Similarly, the appearance of the snail
in the second age bin is unlikely to be simply a consequence of
its larger sample size.

\begin{figure}
    \centering
    \includegraphics[width=0.95\linewidth]{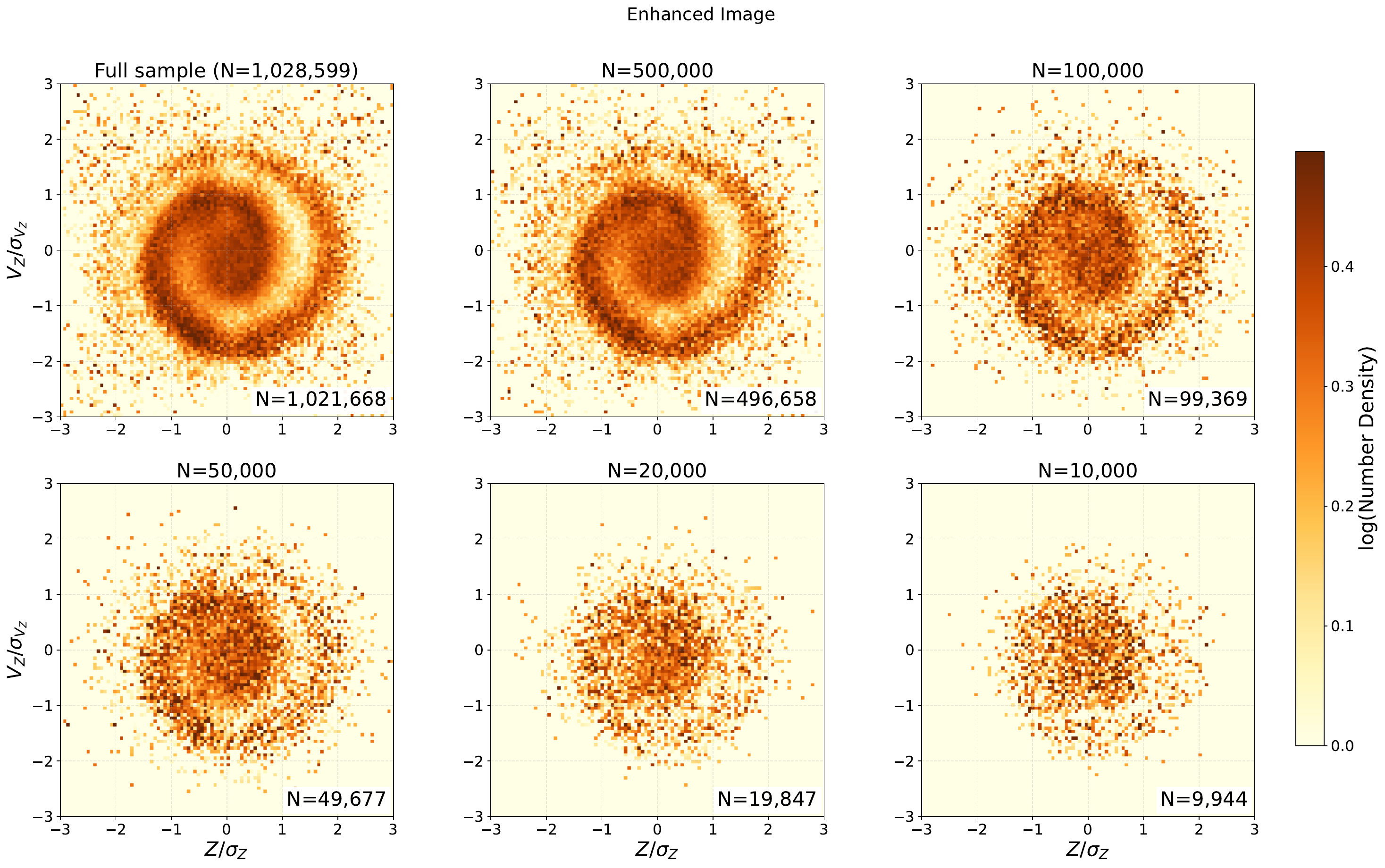}
    \caption{Enhanced phase-space density maps for stars in the $3.0 < \tau < 5.0\ \mathrm{Gyr}$ age bin, constructed using different sample sizes. The number of stars remaining after the $3\sigma$ selection is indicated in each panel.}
    \label{fig:app2}
\end{figure}

To further investigate the sample size required to detect the
Gaia snail, we select stars in the $3.0 < \tau < 5.0\ \mathrm{Gyr}$
age bin and randomly downsample them to obtain samples of
500,000, 100,000, 50,000, 20,000, and 10,000 stars.
As shown in Figure~\ref{fig:app2}, the snail structure remains
marginally detectable with 20,000 stars but becomes difficult to
identify when the sample size is reduced to 10,000 stars. This
provides an empirical indication of the sample size needed to
detect the snail in this age bin. Given that the youngest bin
contains 82,784 stars before phase-space normalization, its lack
of a clear snail feature is unlikely to be caused solely by limited
sample size. Instead, the results suggest that the snail signal
in the youngest population is either weaker or more difficult
to detect for reasons beyond sample size alone.

\end{document}